\documentclass[reprint,superscriptaddress,preprintnumbers,amsmath,amssymb,aps,prd,tightenlines,longbibliography,nofootinbib]{revtex4-2}

\usepackage{graphicx}
\usepackage{xcolor}
\usepackage[sort&compress]{natbib}
\usepackage{amsmath,amssymb,bm,bbm,slashed,amsfonts}
\usepackage{xr-hyper}
\usepackage[colorlinks=true
,urlcolor=blue
,anchorcolor=blue
,citecolor=blue
,filecolor=blue
,linkcolor=purple
,menucolor=blue
,linktocpage=true
,pdfproducer=medialab
,pdfa=true
]{hyperref}
\usepackage{cleveref}
\usepackage{enumerate}
\usepackage{epsfig, subfigure}
\usepackage{setspace}
\usepackage{booktabs, tabularx}
\usepackage{units}
\usepackage{placeins}
\usepackage{multirow}
\usepackage{mathtools}
\usepackage[normalem]{ulem}
\usepackage{physics, dsfont}
\usepackage{verbatim}
\usepackage{soul}
\usepackage{orcidlink}

\usepackage{adjustbox}
\usepackage{cancel}
\usepackage{slashed}
\usepackage{bm}

\crefname{appendix}{appendix}{appendices}
\Crefname{appendix}{Appendix}{Appendices}
\AddToHook{cmd/appendix/before}{\crefalias{section}{appendix}}
\AddToHook{cmd/appendix/before}{\crefalias{subsection}{appendix}}

\let\oldsection\section
\renewcommand{\section}[1]{%
  \par\addvspace{0.5\baselineskip}%
  \refstepcounter{section}%
  \addcontentsline{toc}{section}{\protect\numberline{\thesection}#1}%
  \noindent\textbf{#1.}%
}

\begin{document}

\preprint{}

\title{Naturalness from momentum dependent Higgs couplings} 
 

\author{Pedro Bittar\orcidlink{0000-0002-3684-5692}}
\affiliation{Perimeter Institute for Theoretical Physics, Waterloo, ON, N2L 2Y5, Canada}

\author{Gustavo Burdman\orcidlink{0000-0003-4461-2140}}
\affiliation{Department of Mathematical Physics, Institute of Physics, University of São Paulo, \\
R. do Matão 1371, São Paulo, SP 05508-090, Brazil}
\affiliation{Center for Theoretical Physics, Columbia University, New York NY 10027, USA}

\author{Lian-Tao Wang\orcidlink{0000-0001-6826-5142}}
\affiliation{Leinweber Institute for Theoretical Physics, The University of Chicago, Chicago, IL 60637, USA}
\affiliation{Enrico Fermi Institute, Kavli Institute for Cosmological Physics, and Department of Physics, The University of Chicago, Chicago, IL 60637, USA}

\begin{abstract}
We investigate how momentum-dependent Higgs interactions can stabilize the electroweak scale while remaining compatible with LHC data. Starting from a gauge invariant non-local effective action, we describe the top Yukawa interaction through form factors, momentum dependent functions constrained by symmetry and analyticity. We expand them in a basis with physical thresholds and controlled ultraviolet falloff, rendering the top loop correction to the Higgs mass finite. Fitting the form factors at fixed tuning to inclusive and differential measurements of top and Higgs production, we identify profiles with sub-TeV new physics scales that allow $20\%$ top loop tuning while describing Run 2 data as well as the Standard Model (SM). Our projections indicate that top loop tuning of $8\%$ remains viable at the  HL-LHC even with measurements compatible with the SM. 
\end{abstract}

\maketitle

\let\section\oldsection

\section{Introduction}
\label{sec:intro}

The Large Hadron Collider (LHC) has operated for about 18 years and is expected to run for another decade. One of its main motivations has been to understand the origin and stability of the weak scale. Many solutions to the hierarchy problem, including supersymmetry, composite Higgs and extra-dimensional models \cite{Dimopoulos:1981zb,Witten:1981nf,Haber:1984rc,Kaplan:1983fs,Contino:2003ve,Arkani-Hamed:1998jmv,Randall:1999ee}, predict new particles near the TeV scale. The absence of evidence to date for such particles at the LHC has placed stringent constraints on these scenarios.

The ultraviolet (UV) sensitivity of the Higgs mass is closely tied to the point-like nature of its interactions in the SM. However, interactions measured at the weak scale do not need to retain their strength at arbitrarily short distances. In particular, the top-quark loop correction can be suppressed if the top Yukawa interaction weakens at large virtual momenta. The same dynamics responsible for this suppression can also lead to observable signatures at the LHC. Such behavior can arise from different microscopic dynamics, with composite and holographic Higgs models providing concrete examples.

To capture this mechanism, the momentum dependence relevant to naturalness must be retained in the effective action. Integrating out the underlying dynamics generally produces a non-local effective action. Ordinarily, this action is expanded in local operators, order by order in momenta over the heavy mass scale, as in SMEFT \cite{Brivio:2017vri}. Here, however, retaining the full momentum dependence is essential, since the UV behavior of the Yukawa interaction controls the size and finiteness of the top loop correction to the Higgs mass. We encode this momentum dependence in Higgs form factors which recover the SM interactions at low energies and soften the Higgs amplitudes at high energies.

The kinematic effects of Higgs form factors were introduced in \cite{Isidori:2013cga,Isidori:2013cla} and studied at colliders in \cite{Goncalves:2017iub,Goncalves:2018pkt,Goncalves:2020vyn,MammenAbraham:2021ssc,Han:2023krp}. Explicit BSM realizations were considered in \cite{Bittar:2022wgb,Banerjee:2021efl,Englert:2012dq}, and their connection to naturalness in \cite{Bittar:2022wgb,Bellazzini:2015cgj,Bally:2022naz,Chung:2023gcm,Chung:2023iwj,Hill:2025keg,Hill:2024qac}. In composite and holographic Higgs models, the Higgs mass becomes calculable when sum rules are satisfied \cite{Pomarol:2012qf,Contino:2006qr,Contino:2010rs,Marzocca:2012zn,Bittar:2022wgb}.

A more general approach is to take the form factors themselves as the starting point, rather than deriving them from a specific UV theory. In position space, their momentum dependence translates into non-local interactions between fields at different spacetime points. General principles of QFT constrain these interactions. Poincaré invariance determines the momentum invariants on which the form factors depend, while gauge invariance requires additional gauge vertices to satisfy Ward identities~\cite{Ball:1980ay}. Wilson lines provide a way to generate these gauge vertices, as in non-local quark models and unparticle theories~\cite{Terning:1991yt,Holdom:1992fn,LewisLicht:2008mv,Ilderton:2008ab}. The form factor analytic structure reflects the physical states and thresholds of the underlying theory. In addition, their UV falloff must be sufficiently fast to make the radiative correction to the Higgs mass finite. Even after imposing these consistency conditions, considerable freedom remains in the momentum dependence of the form factors. This freedom allows us to investigate which form-factor profiles are favored by collider data for a given degree of Higgs mass tuning.

In this work, we construct a gauge-invariant non-local effective action for the top Yukawa interaction. We expand the form factors in a basis of analytic functions incorporating physical thresholds and a controlled UV falloff. By fitting them to inclusive and differential measurements of Higgs and top production, we identify the preferred momentum profiles and the least tuning found compatible with data. We find that form factors with top-loop tuning at the $20\%$ level describe Run 2 data as well as the SM. While the HL-LHC substantially extends the sensitivity to these interactions, relatively mild tuning remains viable even if future measurements agree with the SM. Our results motivate precision and energy-frontier colliders to explore the momentum dependence of Higgs interactions and its connection to naturalness.

\section{Non-Local Effective Action for the Higgs Yukawa Coupling}
\label{sec:nonlocal_actions}

Using the Wilson line construction of~\cite{Mandelstam:1962mi,Terning:1991yt}, we write the gauge-invariant non-local Yukawa action as
\begin{alignat}{5}
    \nonumber S  = \int &d^4 x \,d^4y \,d^4z \,F(x,y,z)\\
    & \bar Q(x) W_Q(x,y) \,\tilde H(y) W_u(y,z) u(z) + h.c.
\end{alignat}
where $F(x,y,z) $ is a non-local form factor that includes the Yukawa coupling, and $W_{j}(x,y)$ are Wilson lines in the corresponding fermion representations,
\begin{align}
    W_j(x,y)
    = \mathcal P \exp\left[
        i\int_y^x d\xi^\mu
        g_G V_\mu^a(\xi)T^a_j
    \right] 
\end{align}
The Wilson line integral follows a chosen path $\xi^\mu$ from $y$ to $x$, $T_j^a$ are the corresponding gauge group generators and $g_G$ the associated gauge couplings.

The form factor is introduced to serve three distinct physical roles across different scales. At short spacetime separations, it softens the ultraviolet behavior of Higgs interactions, with the aim of rendering the radiative corrections to the Higgs mass finite. At intermediate scales, it encodes new dynamics beyond the SM, including physical thresholds that are reflected in its analytic structure. Finally, at sufficiently large separations, it recovers the local structure of the SM Yukawa interaction when the particles in the processes are mostly on shell.

Without locality, the form factor can in principle be an arbitrary function of the momenta. However, basic consistency conditions of QFT can be imposed to constrain its behavior.
Poincar\'e symmetry constrains $F$ to depend only on three independent invariants formed from the coordinate differences $x-y$ and $z-y$. Thus, in momentum space and to zeroth order in the gauge couplings, the Yukawa vertex is given by
\begin{align}
    \Gamma^{(0)}
    = F(p_Q^2,p_t^2,p_H^2), \qquad  p_H^\mu=(p_Q-p_t)^\mu.
\end{align}

\noindent Expanding the Wilson line to higher orders in the gauge coupling gives rise to new momentum dependent vertices that have dynamical gauge bosons associated to them. For simplicity, we choose straight Wilson lines ~\cite{Beneke:2011jk}, parametrized by $\xi_Q^\mu(s)=y+s(x-y)$ and $\xi_t^\mu(s)=y+s(z-y)$. Then, keeping the Higgs background field, the form factor with a single gauge boson is 
\begin{align}
    \Gamma_{a}^{\mu}
    ={}& g_G \int_0^1 ds\,
    \Big[
        T_Q^a\tilde H\,
        F_Q^{\prime\mu}(p_Q-sk,p_t)
        \nonumber\\
        &\hspace{13mm}
        +\tilde H T_t^a\,
        F_t^{\prime\mu}(p_Q,p_t+sk)
    \Big].
    \label{eq:Yukawa_one_gauge_vertex}
\end{align}

\noindent At second order, the two gauge bosons can attach to the same
Wilson line or to different lines. Suppressing the momentum
arguments, the vertex takes the form
\begin{align}
    \Gamma_{ab}^{\mu\nu}
    = g_G \,g_{G'} \Bigg[&
    \int_0^1 ds\int_0^s dt\,
    \Big[
        T_Q^aT_Q^b\tilde H\,F_{QQ}^{\prime\prime\mu\nu}
        +\tilde H T_t^bT_t^a\,F_{tt}^{\prime\prime\mu\nu}
    \Big]
    \nonumber\\
    &+\int_0^1 ds\int_0^1 dt\,
        T_Q^a\tilde H T_t^b\,F_{Qt}^{\prime\prime\mu\nu}
    \Bigg]
    \nonumber\\
    &+\bigl(a,\mu,k_1\leftrightarrow b,\nu,k_2\bigr).
    \label{eq:Yukawa_two_gauge_vertex}
\end{align}

\noindent Here primes denote derivatives of the momentum-space form factor. The full momentum dependence and the form factor momentum derivatives are defined in Appendix~\ref{app:defs}. Gauge invariance constrains these new vertices to respect their respective Ward identities when contracting with the external gluon momenta. 

\begin{figure}
    \centering
    \makebox[229.52477pt][l]{\raisebox{0pt}[78.2182pt][0pt]{%
        \includegraphics[trim=2pt 2pt 2pt 2pt]{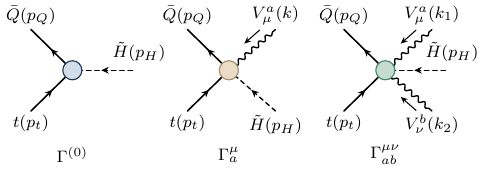}}}
    \caption{The momentum dependent Yukawa vertex and the contact vertices with one and two
    gauge bosons. The arrows follow the momentum routing
    $p_Q=p_t+p_H+\sum_j k_j$.}
    \label{fig:yukawa-gauge-vertices}
\end{figure}

Beyond Poincaré and gauge invariance, we constrain the form factor through its analytic structure in the complex momentum plane. In particular, we require analyticity in the Euclidean region, while allowing singularities associated with physical states and thresholds in the timelike region. Under suitable assumptions about its asymptotic behavior, which we impose below to ensure a finite Higgs correction, dispersion relations then relate the form factor at arbitrary complex momenta to its spectral discontinuities.

As usual, in the broken phase the Yukawa coupling splits into two contributions: one for the background Higgs vacuum expectation value (VEV) and one for a dynamical Higgs boson. The background term will lead to a mass form factor contribution to the quarks while the dynamical Higgs retain the full momentum dependence of the form factor. With $\langle H^0\rangle=v/\sqrt{2}$, we define the top mass form factor as
\begin{align}
    M_t(p_Q^2,p_t^2)\equiv \frac{v}{\sqrt{2}}F(p_Q^2,p_t^2,0)
\end{align}

\noindent In the top two-point function, the constant Higgs background sets $p_H^\mu=0$ and hence $p_Q=p_t\equiv p$. The pole mass satisfies the gap equation
\begin{align}
    m_t = M_t(p^2,p^2)\Big|_{p^2=m_t^2}.
\end{align}

\noindent The Yukawa coupling is rescaled from its SM value by the on-shell to zero-momentum Higgs form factor ratio,  $\kappa_t = F(m_t^2,m_t^2,m_h^2)/F(m_t^2,m_t^2,0)$. In Ref.~\cite{Beenakker:1999hi}, a related non-local top Yukawa action was used to resum the top-quark self-energy in a gauge invariant way.

\begin{figure}
    \centering
    \makebox[213.54634pt][l]{\raisebox{0pt}[55.82346pt][0pt]{%
        \includegraphics[trim=2pt 2pt 2pt 2pt]{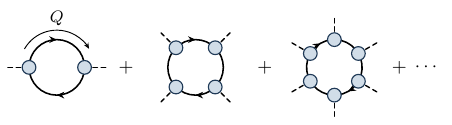}}}
    \caption{Top-loop expansion contribution to the Higgs Coleman--Weinberg
    potential. Dashed lines denote zero-momentum insertions and circular
    blobs represent $M_t(Q^2)$.}
    \label{fig:top-CW}
\end{figure}

To make the Higgs mass parameter calculable, the form factor needs to ensure the loop contributions to the Higgs two point function are finite. Assuming a constant Higgs background $H^0=h/\sqrt{2}$ with $p_H^2=0$, we can integrate out the top quark at one loop to obtain the Coleman--Weinberg potential,
\begin{align}
    V_t(h)= -\frac{N_c}{8\pi^2} \int dQ^2 Q^2 \log\left[1+\frac{h^2}{v^2}\frac{|M_t(Q^2)|^2}{Q^2}\right]
\end{align}

\noindent where $M_t(Q^2)\equiv M_t(Q^2,Q^2)$ and $Q$ is the euclidean momentum running inside the top-loop as indicated by Fig.~\ref{fig:top-CW}. The loop contribution to the Higgs mass parameter can be obtained from the second derivative of the potential near the origin,
\begin{align}
    \delta m_H^2
    & =
    \left.\frac{d^2V_t}{dh^2}\right|_{h=0} =
    -\frac{N_c}{4\pi^2 v^2}
    \int_0^\infty dQ^2
    \left| M_t(Q^2)
    \right|^2.
    \label{eq:delta_H}
\end{align}

\noindent The one loop correction $\delta m_H^2$ is UV finite provided the momentum-dependent top mass falls as $M_t(Q^2)\sim(Q^2)^{-\nu}$ at large Euclidean momentum, with $\nu>1/2$. The absence of fine tuning means $\delta m_H^2$ is comparable to the SM value. We estimate the tuning associated with the top loop by
\begin{align}
    \Delta_t \equiv \frac{|\delta m_H^2|}{\mu_{\rm EW}^2},
    \qquad
    \mu_{\rm EW}^2 \equiv \frac{m_h^2}{2},
\end{align}
where $\mu_{\rm EW}^2$ is the magnitude of the Higgs mass parameter
in the tree-level SM potential. For $\Delta_t \gg 1$, the bare Higgs mass parameter must cancel the top-loop correction to a relative precision of order $\Delta_t^{-1}$.

After EWSB, the non-local quadratic action for the top quark is
\begin{align}
    S_t[A,h]
    =\int d^4x\,d^4y\,\bar t(x)K[A,h](x,y)t(y).
\end{align}
Focusing on the gluon insertions and 
expanding the kernel in powers of the QCD $g_s$ gives
\begin{align}
    K[A,h]
    ={}&K_0+h\Gamma_h
    +g_s A_\mu^a\Gamma_g^{a\mu}
    +\frac{g_s^2}{2}A_\mu^aA_\nu^b\Gamma_{gg}^{ab,\mu\nu}
    \nonumber\\
    &+g_s h A_\mu^a\Gamma_{hg}^{a\mu}
    +\frac{g_s^2 h}{2}A_\mu^aA_\nu^b\Gamma_{hgg}^{ab,\mu\nu}
    +\dots
    \label{eq:top-kernel-expansion}
\end{align}
The broken-phase vertices and their momentum arguments are defined
in Appendix~\ref{app:ggh_AAh}. In particular, $\Gamma_g^{a\mu}$
contains both the ordinary QCD term and the non-local VEV contribution.
Integrating out the top gives the effective action
\begin{align}
    S_{\rm eff}=-i\,\mathrm{Tr}\ln K[A,h].
\end{align}

\noindent Thus, the collider observables we consider use the VEV contributions from Fig.~\ref{fig:yukawa-gauge-vertices} to the top propagator and the $t\bar t g$ and $t\bar t gg$ vertices. Additionally, we have the corresponding dynamical Higgs vertices $t\bar t h$, $t\bar t hg$, $t\bar t hgg$ and the loop-induced $hgg$ and $h\gamma\gamma$ vertices of $S_{\rm eff}$.

\section{Phenomenological implications}

In this section, we ask how much the top-loop correction to the Higgs mass parameter can be reduced while remaining compatible with collider data. In the following, we choose a basis of analytic functions that satisfy the criteria of the previous section and fit the expansion coefficients using Higgs production and decay data along with inclusive and differential measurements of $pp\to t\bar t$ and $pp\to t\bar t h$. The coefficients of the expansion allow the momentum dependence of the form factor to vary in the fit. 
We report the form-factor profile with the smallest tuning $\Delta_t$ found in our scan that describes the selected Run 2 measurements about as well as the SM.

For simplicity, we choose a factorized parametrization of the form factor momentum dependence,
\begin{align}
    &M_t(p_Q^2,p_t^2) = m_t \frac{g_1(p_Q^2) g_2(p_t^2)}{g_1(m_t^2) g_2(m_t^2)},
    \\
    &F(p_Q^2,p_t^2,p_H^2) = \frac{\sqrt{2}}{v} M_t(p_Q^2,p_t^2)g_3(p_H^2).
\end{align}

\noindent We then expand the functions $g_i$ in a basis chosen to ensure a finite top-loop correction to the Higgs mass parameter, control the UV falloff at large spacelike momenta, and  to accommodate timelike thresholds. For each profile $g_i$, we introduce a branch cut starting at $p^2=M_i^2$. Then, a useful parametrization is given by 
\begin{align}
    g_i(p^2) &= \bigl[1-w_i(p^2)\bigr]^{2\nu_i}
    \left[1+\sum_{n=1}^{N}c_{in}\,w_i(p^2)^n\right],
    \\
    w_i(p^2) &\equiv \frac{\sqrt{1-\frac{p^2+i0}{M_i^2}}-1}{\sqrt{1-\frac{p^2+i0}{M_i^2}}+1},
    \qquad i=1,2,3 ,
\end{align}

\noindent where $c_{in}$ are the fit coefficients. At large spacelike momenta the $\nu_i$ coefficients controls the UV falloff. The scaling $g_i(-Q^2)\sim (Q^2)^{-\nu_i}$ gives $M_t(-Q^2)\sim (Q^2)^{-(\nu_1+\nu_2)}$. We impose $\nu_1+\nu_2>1/2$ to ensure convergence of the top-loop correction to the Higgs mass parameter~\eqref{eq:delta_H}. With sufficiently many terms, this expansion can describe a wide range of momentum dependences while preserving the assumed threshold behavior and UV falloff.

The fermion thresholds $M_1$ and $M_2$ set the momentum scales of the spacelike profiles that enter the Higgs mass correction, 
\begin{align}
    |\delta m_H^2|
    &= \frac{N_c}{4\pi^2}\frac{m_t^2}{v^2}\,M_1^2
       \left[\int_0^\infty dx\,
       \left|\frac{g_1(-M_1^2x)g_2(-M_1^2x)}{g_1(m_t^2)g_2(m_t^2)}\right|^2\right].
       \label{eq:delta_m_eval}
\end{align}

\noindent The integral in square brackets in \eqref{eq:delta_m_eval} depends on the shape of the profiles through the coefficients $c_{in}$ and the exponents $\nu_i$, as well on the ratio $M_1/M_2$. When the two thresholds are comparable and both lie well above $m_t$, the magnitude of the corrections grows quadratically with the fermion threshold scale, as expected by naturalness.

For simplicity, we impose $g_1=g_2$ and $M_1=M_2$. At each fixed $\Delta_t$, we vary the form-factor profiles and determine the common fermion threshold for each trial profile by solving Eq.~\eqref{eq:delta_m_eval}. The least tuning found in the scan corresponds to the largest $\Delta_t^{-1}$ for which the form factors describe the selected Run 2 measurements about as well as the SM. Appendix~\ref{app:fit} gives the scan procedure and the quantitative criterion for this comparison.

\subsection*{Results}

\begin{figure}[t]
    \centering
    \includegraphics[width=\linewidth]{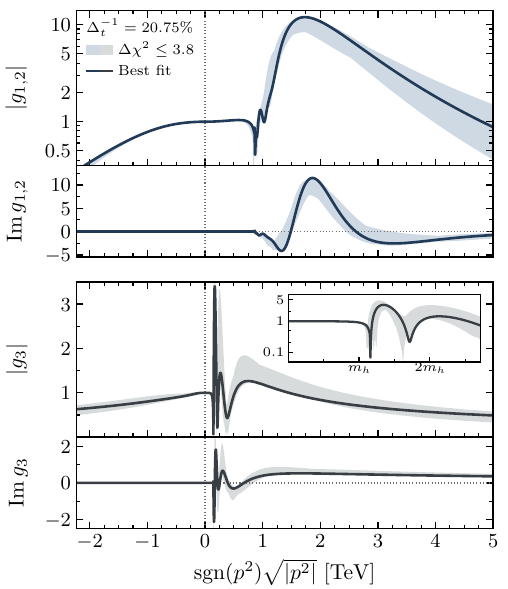}
    \caption{Magnitude and imaginary part of the form factors at $\Delta_t^{-1}=20.75\,\%$. Negative and positive values on the horizontal axis correspond to spacelike and timelike momenta, respectively. Solid curves show the benchmark, and shaded bands show the envelope of the $\Delta \chi^2\leq 3.8$ profiles at the same tuning. The insets magnify the low-momentum regions around the $g_3$ threshold.}
    \label{fig:form_factor_fit}
\end{figure}

Figure~\ref{fig:form_factor_fit} shows the form factors at $\Delta_t^{-1} = 20.75\,\%$, the least-tuned setting in our scan that describes the selected Run 2 measurements about as well as the SM. The common fermion threshold is $M_{1,2}\simeq0.86\,\mathrm{TeV}$, and the Higgs threshold is $M_3=144\,\mathrm{GeV}$. The full set of parameters of the benchmark fit are given in Appendix~\ref{app:fit}. The solid curve is the best-fit form factor that we choose as our benchmark. The shaded bands span the sampled profiles whose $\chi^2$ is at most $3.8$ higher than the benchmark $\chi^2(\theta_{\rm fit})\simeq \chi^2_{\rm SM}$.

Minimizing the  Higgs tuning generally reduces the fermionic threshold scales, thus increasing the sensitivity of the LHC to the momentum dependence of the form factors. Gluon fusion is particularly sensitive to this low threshold. The dressed top mass is suppressed at the Euclidean momenta that runs in the loop. This suppression tends to reduce the triangle amplitude since the loop needs a chirality flip on a top line. The on-shell coupling modifier $\kappa_t =g_3(m_h^2)\simeq 0.91$ further suppresses the ordinary triangle. However, the Wilson-line contact terms probe the slope of $g_3$ between $p^2_H=0$ and $m_h^2$ and interfere with the triangle. The overall result is a gluon-fusion rate that is close to the SM value for the fitted profile. The same form factors modify the top-loop contribution to $h\to\gamma\gamma$. However, the SM $W$ loop dominates the diphoton amplitude, so the partial width is less sensitive to changes in the top loop. Top-pair production constrains the fermion profiles through the top-pole residue and their spacelike momentum dependence. In addition, boosted $t\bar t H$ probes higher top virtualities and, through its contact terms, the Higgs profile above $m_h$.

In the form factors of Fig.~\ref{fig:form_factor_fit}, the magnitude of the common fermion profile dips just above threshold, at $\sqrt{p^2}\simeq 0.86\,\mathrm{TeV}$. On the bottom panel, the first Higgs dip lies close to the preferred threshold at $\sqrt{p^2}\simeq144 \,\mathrm{GeV}$. All local minima we found place the dips and peaks of both profiles in similar momentum ranges. The fits prefer a fermion profile with a smooth continuum tail after its branch point at $M_{1,2}\simeq0.86\,\mathrm{TeV}$ and favor a rapid change in $g_3$ near the Higgs threshold, which lies at $M_3=144\,\mathrm{GeV}$ for the benchmark.

\begin{figure}[t]
    \centering
    \includegraphics[width=\linewidth]{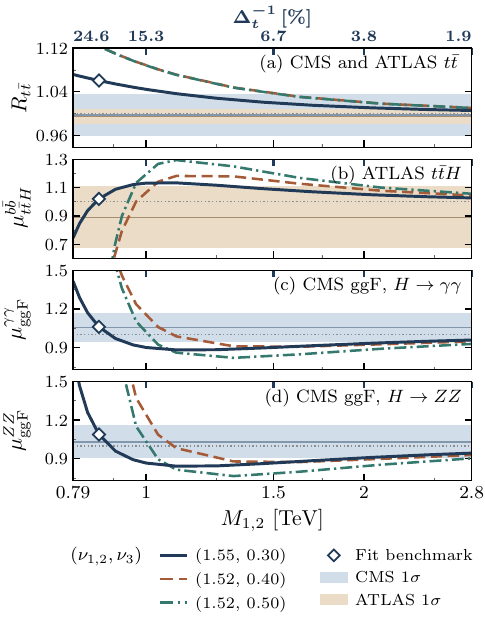}
    \caption{Rates and signal strengths at $\sqrt{s}=13$ TeV along scans of $M_{1,2}$ at fixed $M_3/M_{1,2}$ and fixed basis coefficients. The dashed and dash-dotted curves are comparison trajectories with UV powers varied from the best-fit value. The top axis gives the inverse tuning $\Delta_t^{-1}$ in percent at each $M_1$ along the solid benchmark trajectory. The diamonds mark the best-fit point at $\Delta_t^{-1}=20.75\%$. Blue and yellow bands show the CMS and ATLAS $1\sigma$ uncertainties, respectively.}
    \label{fig:rates}
\end{figure}

Figure \ref{fig:rates} shows how different rates change as we vary the common fermion threshold $M_{1,2}$, holding $M_3/M_{1,2}$ and the coefficients $c_{in}$ fixed. Each curve corresponds to a fixed choice of the UV exponents $\nu_i$. In panel (a), $R_{t\bar t}$ is the $t\bar t $ production cross section summed over the CMS $m_{t\bar t}$ bins and divided by the corresponding SM prediction. The CMS band comes from the lepton+jets spectrum~\cite{CMS:2021vhb}, while the ATLAS band shows the inclusive $t\bar t$ cross section measured in the $e\mu$ channel relative to its inclusive SM prediction~\cite{ATLAS:2025iza}. Although the benchmark lies above the experimental bands in the ratio to the SM, where the common QCD $K$-factor cancels bin by bin, it remains compatible with the full $m_{t\bar t}$ spectrum due to the large QCD theory uncertainties. In panel (b), $\mu_{t\bar tH}^{b\bar b}$ is the $t\bar tH$ cross section times $\mathrm{BR}(H\to b\bar b)$, normalized to the SM prediction for Higgs rapidity $|y_H|<2.5$. We show the experimental band from the six ATLAS $p_T(H)$ bins of ~\cite{ATLAS:ttHbb2025}. Panels (c) and (d) compare with the CMS gluon-fusion signal strengths for $X=\gamma\gamma,ZZ$ \cite{CMS:2026zxu}. We compute each as $\mu_{\rm ggF}^{X}=(\Gamma_{gg}/\Gamma_{gg}^{\rm SM})[\mathrm{BR}(H\to X)/\mathrm{BR}_{\rm SM}(H\to X)]$, using the modified one-loop widths. 

Starting from the benchmark in Figure~\ref{fig:rates}, lowering the thresholds produces only a modest increase in $R_{t\bar t}$, while the $t\bar t H$ and gluon-fusion rates move in opposite directions. As $M_3$ approaches $m_h$, the on-shell coupling $\kappa_t=g_3(m_h^2)$ decreases, and the low-$p_T$ cross sections that dominate $t\bar tH$ production fall approximately as $\kappa_t^2$. The smaller coupling also suppresses the gluon-fusion triangle amplitude, but the Wilson-line contact terms more than compensate, increasing the gluon fusion rate. The enhancement is larger in $ZZ$ than in $\gamma \gamma$ because the larger top-loop amplitude reduces the diphoton width through the destructive interference with the $W$ loop. Raising the thresholds away from the benchmark point moves the variation of the form factors to higher momenta, eventually bringing all four rates closer to the SM at the cost of greater tuning.
Along the benchmark curve, $\Delta_t^{-1}$ goes from $20.75\%$ at $M_{1,2}=0.86\,\mathrm{TeV}$ to $2\%$ at $2.8\,\mathrm{TeV}$. Taken together, these results show that the less tuning we allow in the Higgs mass, the more the fit relies on momentum dependence in the form factors to reproduce the measured rates.

\begin{figure}[t]
    \centering
    \includegraphics[width=\linewidth]{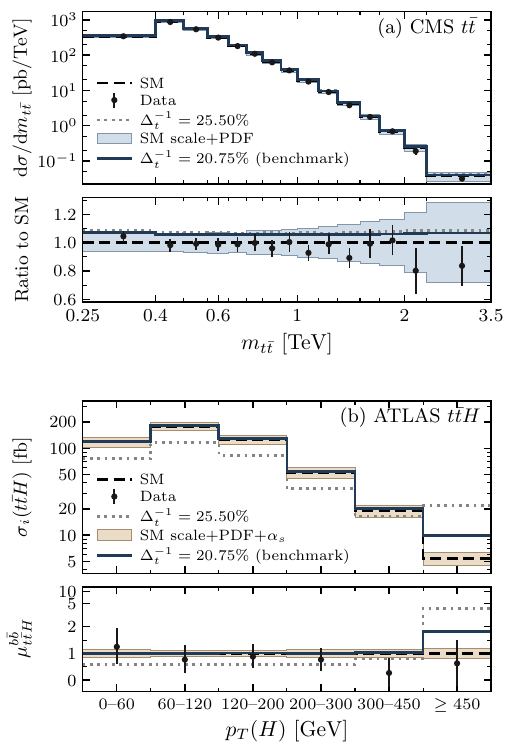}
    \caption{Binned distributions at $\sqrt{s}=13$ TeV. (a) CMS lepton+jets $m_{t\bar t}$ spectrum and ratio to the SM~\cite{CMS:2021vhb}. (b) Predicted $t\bar tH$ cross sections and ATLAS $H\to b\bar b$ signal strengths in $p_T(H)$ bins for $|y_H|<2.5$~\cite{ATLAS:ttHbb2025}. The solid blue curve is the form-factor best fit ($\Delta_t^{-1}=20.75\%$). The dotted gray curve corresponds to a less fine-tuned point on the same parameter trajectory ($25.5\%$), obtained by lowering both  $M_{1,2}$ and $M_3$ with the other parameters and ratio $M_{1}/M_3$ fixed. Shading shows SM theory uncertainties.}
    \label{fig:distributions_ttbar_tth}
\end{figure}

Figure \ref{fig:distributions_ttbar_tth} shows how the changes in the total rates are distributed across bins.  We use the benchmark point with $\Delta_t^{-1}=20.75\%$ as well as a somewhat less tuned point on the fixed coefficient trajectory, $M_{1,2}=0.78\,\mathrm{TeV}$ and $\Delta_t^{-1}=25.5\%$.
In both cases there is a nearly uniform enhancement of the $m_{t\bar t}$ spectrum. On the other hand, the $t\bar t H$ distribution changes shape, most notably at large values of $p_T(H)$. In this region, the top virtuality is higher which in turn probes the rise of the form factors $g_{1,2}(p^2)$ as seen in Fig.~\ref{fig:form_factor_fit}. This excess  is more pronounced for the less tuned case since the form factor rise appears earlier. The total rate obtained using the less tuned fit falls with respect to the best fit, as it can be seen in Figure~\ref{fig:rates}, since there is a suppression in the low $p_T$ bins, where most of the events are.

\begin{figure}
    \centering
    \includegraphics[width=\linewidth]{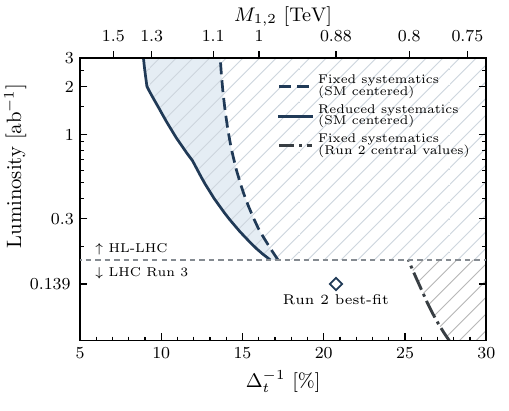}
    \caption{
    Projected $95\%$ CL exclusion in $\Delta_t^{-1}$ as a function of luminosity. Above the horizontal dashed line, we profile the likelihood at each tuning and luminosity using SM central values at $\sqrt{s}=14$ TeV. The dashed and solid curves show the exclusion boundaries for fixed and reduced systematics, respectively. Below the horizontal dashed line, the dash-dotted curve retains the experimental central values of the Run 2 measurements and rescales their statistical uncertainties to the expected Run 3 event yields at $\sqrt{s}=13.6$ TeV, keeping the fractional systematic uncertainties fixed. Under this extrapolation, the best-fit benchmark obtained from Run 2 data at $139,\mathrm{fb}^{-1}$, marked by the open diamond, remains consistent with the projected full Run 3 measurements. 
    }
    \label{fig:HL_projection}
\end{figure}

To assess how far the HL-LHC can test this mechanism, we extend our analysis to projected measurements at $\sqrt{s}=14\,\mathrm{TeV}$. We allow the fermion and Higgs form factors to vary in their thresholds, the positions and sizes of their dips and peaks, and their ultraviolet falloff over the ranges specified in Appendix~\ref{app:fit}. In Figure~\ref{fig:HL_projection}, we display the expected exclusion reach for the inverse tuning parameter as a function of the integrated luminosity. In the upper panel, for the HL-LHC projection, we center the rates and spectra on the SM predictions and scale the statistical errors with the expected event yields. The lower panel shows a separate projection of full Run 3 data at $13.6$ TeV using the Run 2 central values, with the diamond marking the Run 2 benchmark. The gain in reach across the panel break reflects the shift to SM central values and the increase in collision energy. The dashed and dot-dashed curves hold the fractional systematic errors of Run 2 fixed. For the solid curve, we adopt the factor-of-two reduction used by SMEFiT~\cite{Celada:2024mcf}. At each luminosity and fixed $\Delta_t^{-1}$, we refit the fermion and Higgs form factors, allowing their thresholds, dips and peaks, and ultraviolet falloff to vary. For our scan, at $3\,\mathrm{ab}^{-1}$, a profile with $\Delta_t^{-1}=8\%$ remains compatible with the projected data even with reduced systematics. 

The HL-LHC substantially extends the reach for momentum dependent top Yukawa interactions. However, the form factors can still adjust so that the measured rates and spectra remain close to the SM while the top Yukawa softens at the Euclidean momenta that control the Higgs mass correction. Our projections indicate that models with top-loop tuning of order $10\%$ could remain allowed after the HL-LHC, even if measurements agree with the SM, based on the observables considered here.

The form-factor analysis we presented can be extended by probing the top Yukawa over a wider range of virtualities. Loop-induced processes sample virtual momenta even for an on shell Higgs, and differential measurements can probe configurations with off-shell top quarks or Higgs bosons. As we showed above, in $t\bar tH$, the ratio of high- to low-$p_T(H)$ rates can reveal distortions that are small in the inclusive rate. As Run 3 and HL-LHC measurements become available, we leave the study of this ratio and of $t\bar t\gamma$, $t\bar tZ$, boosted Higgs production in gluon fusion, and $gg\to h^*\to Z^{(*)}Z^{(*)}\to4\ell$ to a longer version of this work. Probing complementary momentum regions can narrow the range of form-factor shapes compatible with SM-like data and thereby strengthen the bound on how much the top-loop correction can be reduced.

\section{Conclusions}
\label{sec:conclusions}

In this paper, we investigate electroweak naturalness through the momentum dependence of the top Yukawa interaction induced by new dynamics coupled to the Higgs sector, without committing to a particular microscopic origin. Starting from a gauge invariant non-local action, we relate the finite top loop contribution to the Higgs mass to a broad range of collider observables. By fitting the form factors at fixed tuning, we identify the momentum profiles favored by collider data. We report the form factor profiles with sub-TeV thresholds that allow for top-loop tuning at the $20\%$ level while describing Run 2 data as well as the SM.

In our construction, the Higgs mass tuning depends not only on the scale of new physics but also on the momentum profile of the interactions. Under the current constraints from data, different form factor profiles can lead to similar collider predictions while giving substantially different corrections to the Higgs mass. In particular, a strong suppression of the top Yukawa interaction for Euclidean momenta does not necessarily lead to large deviations in collider observables. The HL-LHC will probe a substantial region of parameter space of these interactions. However, even if the measurements agree with the SM, top-loop tuning at the $8\%$ level remains viable under our projection assumptions. Thus, agreement with the SM at the HL-LHC would not, by itself, establish that the electroweak scale is highly fine-tuned.

More stringent constraints on Higgs mass tuning can be obtained through detailed studies of kinematic distributions at higher luminosities and the inclusion of additional production and decay channels. We leave this extension to future work, in which we also plan to extend our analysis to momentum dependent Higgs-gauge and self-interactions. Our approach remains as model independent as possible, characterizing classes of form factors by their threshold scales and UV scaling, subject to a few simplifying assumptions. Ultimately, the form-factor profiles favored by naturalness and collider data may guide the construction of consistent UV theories that stabilize the electroweak scale.

\bigskip
\noindent\textit{Note added:} During the writing of this paper the authors become aware of Ref.~\cite{Banerjee:2026tpx}, where some  of the same aspects of momentum dependent Higgs couplings are studied, mainly gauge invariance. However, that work does not address the connection to naturalness or use current data to constrain generic form-factor profiles, as we do here. 

\bigskip
\noindent\textit{Acknowledgments.---}
The authors thank Peisi Huang for useful discussions. 
PB is supported by Perimeter Institute for Theoretical Physics and was supported by Fundação de Amparo à Pesquisa do Estado de São Paulo (FAPESP) grant number 2025/03848-8, project 2021/11489-7. GB was supported by the FAPESP grants 2019/04837-9 and 2025/19987-7. Research at Perimeter Institute is supported by the Government of Canada through the Department of Innovation, Science and Economic Development Canada and by the Province of Ontario through the Ministry of Research, Innovation and Science. L-T. W. is supported by the U.S.
Department of Energy grant DE-SC0009924. GB thanks the Center for Theoretical Physics at Columbia University for its hospitality. We acknowledge the use of various AI models through OpenAI’s Codex and Anthropic’s Claude Code for assistance with coding, figure preparation, proofreading, and checks of technical correctness and consistency. The authors take full responsibility for the content and results of this work.

\bibliographystyle{apsrev4-1}
\bibliography{FF}

\onecolumngrid

\begin{center}
\textbf{\large Naturalness from momentum dependent Higgs couplings}\\
\vspace{0.05in}
{\itshape\large Supplementary Material}\\
\vspace{0.05in}
\end{center}

\appendix

\counterwithout{equation}{section}

\setcounter{equation}{0}
\setcounter{figure}{0}
\setcounter{table}{0}
\setcounter{page}{1}

\renewcommand{\theequation}{S\arabic{equation}}
\renewcommand{\thefigure}{S\arabic{figure}}
\renewcommand{\thetable}{S\arabic{table}}

\section{Conventions and definitions}
\label{app:defs}
In the gauge vertices, we use the shorthand
\begin{align}
    F(a,b) &\equiv F\bigl(a^2,b^2,(a-b)^2\bigr).
\end{align}
The first and second momentum derivatives are defined by
\begin{align}
    F_Q^{\prime\mu}(a,b)
    &\equiv \frac{\partial F(a,b)}{\partial a_\mu},
    \qquad
    F_t^{\prime\mu}(a,b)
    \equiv \frac{\partial F(a,b)}{\partial b_\mu},
    \nonumber\\
    F_{QQ}^{\prime\prime\mu\nu}(a,b)
    &\equiv \frac{\partial^2 F(a,b)}
    {\partial a_\mu\,\partial a_\nu},
    \nonumber\\
    F_{tt}^{\prime\prime\mu\nu}(a,b)
    &\equiv \frac{\partial^2 F(a,b)}
    {\partial b_\mu\,\partial b_\nu},
    \nonumber\\
    F_{Qt}^{\prime\prime\mu\nu}(a,b)
    &\equiv \frac{\partial^2 F(a,b)}
    {\partial a_\mu\,\partial b_\nu}.
    \label{eq:F_momentum_derivatives}
\end{align}
These derivatives act on all three invariant arguments,
including the dependence on $a\cdot b$ through
$(a-b)^2=a^2+b^2-2a\cdot b$.

\section{Gauge-Yukawa vertices}
\label{app:gauge_vertices}

We use the definitions in Appendix~\ref{app:defs} and take all gluon momenta to enter the vertex, so that $p_Q=p_t+p_H+\sum_i k_i$. For QCD, the Higgs is a color singlet and both fermions carry the generators $T^a$. We suppress the Higgs field and chiral structure below.

For straight Wilson lines, the one-gluon vertex is
\begin{align}
\Gamma_a^\mu
={}&g_sT^a\int_0^1 ds\,
\Big[
F_Q^{\prime\mu}(p_Q-sk,p_t)
+F_t^{\prime\mu}(p_Q,p_t+sk)
\Big].
\label{eq:gauge_vertex_one}
\end{align}
The two-gluon vertex is
\begin{align}
\Gamma_{ab}^{\mu\nu}
={}g_s^2\Bigg\{&
\int_0^1 ds\int_0^s dt\,
\Big[
T^aT^b F_{QQ}^{\prime\prime\mu\nu}
(p_Q-sk_1-tk_2,p_t)
+T^bT^a F_{tt}^{\prime\prime\mu\nu}
(p_Q,p_t+sk_1+tk_2)
\Big]
\nonumber\\
&+\int_0^1 ds\int_0^1 dt\,
T^aT^b F_{Qt}^{\prime\prime\mu\nu}
(p_Q-sk_1,p_t+tk_2)
\Bigg\} +\bigl(a,\mu,k_1\leftrightarrow b,\nu,k_2\bigr).
\label{eq:gauge_vertex_two}
\end{align}
The triangular integrals describe two insertions on the same Wilson line. The square integral describes one insertion on each line. The reversed color order in the second term follows from the orientation of that line. The exchange acts on all gluon labels, including their momenta. For the product kernel $F(a,b)\propto g_1(a^2)g_2(b^2)g_3((a-b)^2)$, the third invariant varies along each path. For example, the two terms in Eq.~\eqref{eq:gauge_vertex_one} sample $[p_H+(1-s)k]^2$ and $(p_H-sk)^2$, respectively.

Gauge invariance requires these form-factor vertices to satisfy the Ward identities. The one-gluon vertex satisfies
\begin{align}
k_\mu\Gamma_a^\mu
=g_sT^a\Big[
F(p_Q,p_t+k)-F(p_Q-k,p_t)
\Big].
\end{align}

\noindent With $K=k_1+k_2$ and $[T^a,T^b]=if^{abc}T^c$, the
two-gluon vertex satisfies
\begin{align}
k_{1\mu}\Gamma_{ab}^{\mu\nu}(p_Q,p_t;k_1,k_2)
={}&g_s\Big[
\Gamma_b^\nu(p_Q,p_t+k_1;k_2)T^a
-T^a\Gamma_b^\nu(p_Q-k_1,p_t;k_2)
\Big]
+ig_s f^{abc}\Gamma_c^\nu(p_Q,p_t;K),
\label{eq:ward_two_gluon_1}
\\
k_{2\nu}\Gamma_{ab}^{\mu\nu}(p_Q,p_t;k_1,k_2)
={}&g_s\Big[
\Gamma_a^\mu(p_Q,p_t+k_2;k_1)T^b
-T^b\Gamma_a^\mu(p_Q-k_2,p_t;k_1)
\Big]
-ig_s f^{abc}\Gamma_c^\mu(p_Q,p_t;K).
\label{eq:ward_two_gluon_2}
\end{align}

The photon vertices follow from the same expressions by replacing $g_sT^a$ with $eQ_t$, where $Q_t=2/3$, for each gauge insertion. The color matrices are then absent, and the commutator terms in the two-boson Ward identities vanish. This replacement applies to the neutral top--Higgs interaction, since the left- and right-handed top fields have the same electric charge.

\section{Higgs production and decay amplitudes}
\label{app:ggh_AAh}

We construct the broken-phase vertices from $\Gamma^{(0)}$, $\Gamma_a^\mu$ and $\Gamma_{ab}^{\mu\nu}$ defined above. In this appendix, these symbols include both chiral contributions,
\begin{align}
    \Gamma_X=\Gamma_{X,R}P_R+\Gamma_{X,L}P_L,
    \qquad P_{R,L}=\frac{1\pm\gamma_5}{2},
\end{align}
where $\Gamma_{X,L}$ follows from the Hermitian-conjugate
interaction.

We take $K_0(p)=\slashed p-M_t(p^2,p^2)$. With the gauge couplings factored out, the vertices entering the loop are
\begin{alignat}{5}
    &\Gamma_h(p',p;q)
    &&=-\frac{1}{\sqrt2}\Gamma^{(0)}(p',p),
    &&p'=p+q,
    \\
    &\Gamma_g^{a\mu}(p',p;k)
    &&=\gamma^\mu T^a
    -\frac{v}{\sqrt2\,g_s}\Gamma_a^\mu(p',p;k),
    \qquad &&p'=p+k,
    \\
    &\Gamma_{gg}^{ab,\mu\nu}(p',p;k_1,k_2)
    &&=-\frac{v}{\sqrt2\,g_s^2}
    \Gamma_{ab}^{\mu\nu}(p',p;k_1,k_2),
    &&p'=p+k_1+k_2,
    \\
    &\Gamma_{hg}^{a\mu}(p',p;q,k)
    &&=-\frac{1}{\sqrt2\,g_s}\Gamma_a^\mu(p',p;k),
    &&p'=p+q+k,
    \\
    &\Gamma_{hgg}^{ab,\mu\nu}(p',p;q,k_1,k_2)
    &&=-\frac{1}{\sqrt2\,g_s^2}
    \Gamma_{ab}^{\mu\nu}(p',p;k_1,k_2),
    &&p'=p+q+k_1+k_2.
\end{alignat}
The vertices without a physical Higgs use $p_H=0$.
Those with a physical Higgs use $p_H=q$.
The factors of $g_s$ in the denominators remove the
couplings already included in the Wilson-line vertices.
The ordinary QCD term appears only in $\Gamma_g^{a\mu}$.

For the loop momentum, we define
\begin{align}
&q+k_1+k_2=0,\qquad
\ell_i=\ell+k_i,\qquad
\ell_{12}=\ell+k_1+k_2,
\nonumber\\
&S_0=S(\ell),\qquad
S_i=S(\ell_i),\qquad
S_{12}=S(\ell_{12}).
\end{align}
The top propagator, without its overall factor of $i$, is
\begin{equation}
S(p)=
\frac{\slashed p+M_t(p^2,p^2)}
{p^2-M_t^2(p^2,p^2)+i0}.
\end{equation}

The top-loop contribution to the $ggh$ amplitude is
\begin{alignat}{2}
    \mathcal M_{ab}^{\mu\nu}
    =ig_s^2\int\frac{d^4\ell}{(2\pi)^4}\mathrm{Tr}\Big\{
    &-S_0\Gamma_h(\ell,\ell_{12};q)
    S_{12}\Gamma_g^{a\mu}(\ell_{12},\ell_2;k_1)
    S_2\Gamma_g^{b\nu}(\ell_2,\ell;k_2)
    &\qquad&\text{(triangle)}
    \nonumber\\
    &-S_0\Gamma_h(\ell,\ell_{12};q)
    S_{12}\Gamma_g^{b\nu}(\ell_{12},\ell_1;k_2)
    S_1\Gamma_g^{a\mu}(\ell_1,\ell;k_1)
    &&\text{(crossed triangle)}
    \nonumber\\[2mm]
    &+S_0\Gamma_h(\ell,\ell_{12};q)
    S_{12}\Gamma_{gg}^{ab,\mu\nu}
    (\ell_{12},\ell;k_1,k_2)
    &&\text{(bubble)}
    \nonumber\\[2mm]
    &+S_0\Gamma_{hg}^{a\mu}(\ell,\ell_2;q,k_1)
    S_2\Gamma_g^{b\nu}(\ell_2,\ell;k_2)
    &&\text{(mixed bubble)}
    \nonumber\\[2mm]
    &+S_0\Gamma_{hg}^{b\nu}(\ell,\ell_1;q,k_2)
    S_1\Gamma_g^{a\mu}(\ell_1,\ell;k_1)
    &&\text{(crossed mixed bubble)}
    \nonumber\\[2mm]
    &-S_0\Gamma_{hgg}^{ab,\mu\nu}
    (\ell,\ell;q,k_1,k_2)
    \Big\}
    &&\text{(contact tadpole)}.
\end{alignat}

\begin{figure*}[t]
    \centering
    \makebox[331.95131pt][l]{\raisebox{0pt}[195.25357pt][0pt]{%
        \includegraphics[trim=2pt 2pt 2pt 2pt]{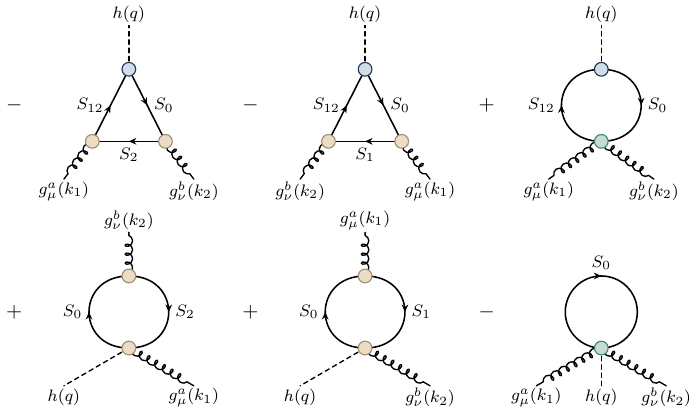}}}
    \caption{Top-loop contributions to the $ggh$ amplitude. The top row shows
    the two triangles and the $h$--$gg$ bubble; the bottom row shows the two
    mixed bubbles and the contact tadpole. The blobs denote the kernel vertices
    for the attached fields. All external momenta are incoming, and the signs
    are those of the trace integrand.}
    \label{fig:ggh-top-loops}
\end{figure*}

\section{Fitting the form factors at fixed tuning}
\label{app:fit}

We calculate $t\bar t$ and $t\bar t h$ at tree level in the $gg$ and $q\bar q$ channels. We implement the dressed top propagator with the full top mass momentum dependence and the Wilson-line vertices of Appendix~\ref{app:gauge_vertices} through custom HELAS routines~\cite{Murayama:1992gi}. For the fit, we reweight the SM phase-space points generated with MadEvent~\cite{Alwall:2014hca} using the nonlocal amplitudes. The one-loop calculation described in Appendix~\ref{app:ggh_AAh} gives the $h\to gg,\gamma\gamma$ partial widths, which we use to obtain the gluon-fusion production ratio and update the Higgs branching fractions entering the signal strengths. We cross-checked the HELAS amplitudes against analytic and semi-analytic benchmarks. For both tree and loop calculations, we check that the results are stable as we increase the number of integration points and require the normalized Ward-identity residuals to be at most $10^{-6}$.

We vary the profile coefficients $c_{in}$ and the Higgs threshold $M_3$ to find the best fit, using
23 observables measured by ATLAS and CMS at $\sqrt{s}=13 \,\rm{TeV}$. These include 15-bin CMS $m_{t\bar t}$ distribution at parton level ~\cite{CMS:2021vhb}, six ATLAS $t\bar t H$ signal strengths in $p_T^H$ bins for $H\rightarrow b\bar b$ ~\cite{ATLAS:ttHbb2025}, and two inclusive CMS gluon-fusion signal strengths for $H\rightarrow \gamma \gamma$ and $H\rightarrow ZZ$ ~\cite{CMS:2026zxu}. We combine the three datasets to construct a Gaussian $\chi^2$ with a block-diagonal covariance matrix. We use the published covariance for the CMS $t\bar t$ distribution. For each signal strength, we average the magnitudes of the upper and lower total errors and combine them with the published correlations to construct the corresponding covariance matrix block. For the form factor parameters $\theta\equiv\{M_i,\nu_i,c_{i1},\dots,c_{iN}\}$, we order the $23$ theory predictions as 
\begin{alignat}{5}
    \mathbf{T}(\theta)=\biggl(
    \underbrace{\sigma_{t\bar t}^1,\ldots, \sigma_{t\bar t}^{15}}_{15\,\text{CMS }m_{t\bar t}\text{ bins}},
    \underbrace{\mu_{t\bar t H}^1,\ldots,\mu_{t\bar t H}^6}
               _{6\,\text{ATLAS }p_T^H\text{ bins}}
    ,\underbrace{\mu_{\mathrm{ggH}}^{\gamma\gamma},\,\mu_{\mathrm{ggH}}^{ZZ}}
               _{2\,\text{CMS rates}}
    &&\biggr)^{\mathsf T}.
\end{alignat}

\noindent Higher-order QCD corrections to the $t\bar t$ spectrum can be sizable and vary across the $m_{t\bar t}$ bins. We take the SM spectrum from the MATRIX NNLO calculation in Fig.~19(a) of Ref.~\cite{CMS:2021vhb} and multiply it in each bin by the non-local ratio to SM computed at LO,
\begin{equation}
    \bar\sigma_{t\bar t}^{\,i}(\theta) = \sigma_{t\bar t, \rm{NNLO}}^{\,i,\mathrm{SM}}\, 
    \left[\frac{\sigma_{t\bar t}^{\,i}(\theta)}{\sigma_{t\bar t,\mathrm{SM}}^{\,i}} \right]_{\rm{LO}}, 
    \qquad i=1,\ldots,15.
\end{equation}

\noindent We use a single nuisance parameter $\eta$, shared by all 15 bins, to propagate the scale and PDF uncertainties to the non-local $t \bar t$ spectrum.
\begin{equation}
    \sigma_{t\bar t}^{\,i}(\theta,\eta)
    =
    \bar\sigma_{t\bar t}^{\,i}(\theta)(1+\eta\,\epsilon_i),
    \qquad |\eta|\leq 1,
\end{equation}

\noindent where $\epsilon_i$ is the fractional half-width of the NNLO SM uncertainty band in bin $i$. Finally, $\chi^2$ is given after minimizing over the nuisance parameter,
\begin{align}
    \chi^2(\theta)= \min_{|\eta|\leq 1} \left( \left[\mathbf{d}-\mathbf{T}(\theta,\eta)\right]^T \mathbf{C}^{-1}\left[\mathbf{d}-\mathbf{T}(\theta,\eta)\right] +\eta^2 \right).
    \label{eq:chi2}
\end{align}

\noindent Here, $\mathbf{T}(\theta,\eta)$ is the theory prediction with nuisance dependent cross-section bins, $\mathbf{d}$ are the 23 measured values by CMS and ATLAS and $\mathbf{C}$ is the block diagonal covariance matrix.

\begin{figure}
    \centering
    \includegraphics[width=\linewidth]{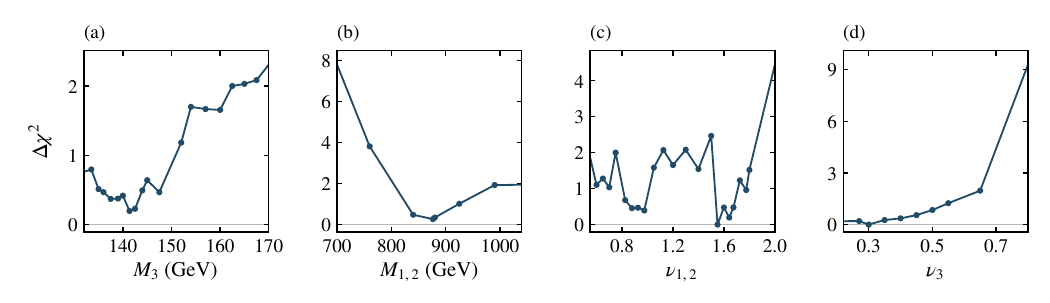}
    \caption{Run 2 likelihood profiles in (a) $M_3$, (b) $M_{1,2}$, (c) $\nu_{1,2}$, and (d) $\nu_3$ at fixed inverse tuning $\Delta_t^{-1}=20.75\%$. At each scan point we refit the remaining parameters and report $\Delta\chi^2$ relative to the best fit at the same tuning.}
    \label{fig:fixed_tuning_profiles}
\end{figure}

Starting from a small basis, we increase the number of coefficients until the form-factor shapes and $\chi^2$ stabilize, which leads us to use nine coefficients each for the fermion and Higgs profiles. We minimize $\chi^2$ locally from different starting profiles with different coefficients, UV powers and thresholds. We use starting profiles spanning $M_{1,2}=0.546$--$1.039\,\mathrm{TeV}$, $M_3=139.5$--$167\,\mathrm{GeV}$, and $\nu_{1,2}=0.69$--$1.98$. Figure~\ref{fig:fixed_tuning_profiles} shows the likelihood profiles at fixed tuning. We stop the $M_3$ scan at $170\,\mathrm{GeV}$ because the higher thresholds we tested gave poorer fits at the same tuning. We then sample more densely around the resulting fits and observe that they lead to form factors with similar shapes. The bands in Fig.~\ref{fig:form_factor_fit} show the envelope of the sampled form factors with $\Delta\chi^2\leq 3.8$ relative to the benchmark at the same tuning. The profile with the lowest $\chi^2$ in the combined sample is selected as our benchmark, with $\chi^2(\theta_{\rm fit})=16.02$.Table~\ref{tab:fixed_tuning_fit} gives the benchmark parameters and their ranges among sampled points with $\Delta\chi^2\leq 3.8$.

\begin{table}[t]
    \centering
    \caption{Benchmark parameters and sampled ranges at fixed inverse
    tuning $\Delta_t^{-1}=20.75\%$, with identical parameters for
    $i=1,2$. The intervals span the sampled points satisfying
    $\Delta\chi^2=\chi^2-\chi^2(\theta_{\rm fit})\leq 3.8$,
    where $\chi^2(\theta_{\rm fit})=16.02$.}
    \label{tab:fixed_tuning_fit}
    \renewcommand{\arraystretch}{1.15}
    \setlength{\tabcolsep}{6pt}
    \begin{tabular}{@{}lrc@{\hspace{16pt}}rc@{}}
        \toprule
        & \multicolumn{2}{c}{$i=1,2$}
        & \multicolumn{2}{c}{$i=3$} \\
        \cmidrule(lr){2-3}\cmidrule(lr){4-5}
        Parameter
        & Benchmark & Sampled range
        & Benchmark & Sampled range \\
        \midrule
        $M_i$ [GeV]
            & $860.56$ & $[801.22,\,1061.78]$
            & $143.78$ & $[132,\,170]$ \\
        $\nu_i$
            & $1.55$ & $[0.55,\,1.80]$
            & $0.30$ & $[0.1948,\,0.674]$ \\
        \midrule
        $c_{i1}$
            & $2.541609$ & $[0.457,\,2.940]$
            & $0.590768$ & $[0.285,\,1.554]$ \\
        $c_{i2}$
            & $2.520567$ & $[-1.873,\,3.864]$
            & $-0.090335$ & $[-0.447,\,1.176]$ \\
        $c_{i3}$
            & $-0.283422$ & $[-4.302,\,1.983]$
            & $0.769889$ & $[-0.254,\,1.472]$ \\
        $c_{i4}$
            & $-4.501776$ & $[-6.213,\,-0.297]$
            & $0.226457$ & $[-0.407,\,1.698]$ \\
        $c_{i5}$
            & $-7.272878$ & $[-8.169,\,2.097]$
            & $-0.152560$ & $[-0.268,\,2.275]$ \\
        $c_{i6}$
            & $-6.942316$ & $[-7.752,\,2.911]$
            & $0.637744$ & $[-0.305,\,1.846]$ \\
        $c_{i7}$
            & $-4.493749$ & $[-4.946,\,2.081]$
            & $0.117089$ & $[-0.883,\,1.015]$ \\
        $c_{i8}$
            & $-1.915525$ & $[-2.124,\,0.999]$
            & $-0.264926$ & $[-1.119,\,0.332]$ \\
        $c_{i9}$
            & $-0.432345$ & $[-0.512,\,0.257]$
            & $-0.112959$ & $[-0.388,\,0.205]$ \\
        \bottomrule
    \end{tabular}
\end{table}

\end{document}